\documentclass[conference]{IEEEtran}
\IEEEoverridecommandlockouts
\usepackage{cite}
\usepackage{amsmath,amssymb,amsfonts}
\usepackage{amsthm}
\usepackage{mathrsfs}
\usepackage{algorithm}
\usepackage{algorithmic}
\usepackage{graphicx}
\usepackage[caption=false,font=footnotesize]{subfig}
\usepackage{textcomp}
\usepackage{xcolor}
\usepackage{geometry}

\def\BibTeX{{\rm B\kern-.05em{\sc i\kern-.025em b}\kern-.08em
    T\kern-.1667em\lower.7ex\hbox{E}\kern-.125emX}}
\begin{document}
\columnsep 0.245in

\title{NORA: Non-Orthogonal RoI-Adaptive Waveform Design for Integrated Sensing and Communication
}

\author{  
Fan~Zhang$^{1}$,~\IEEEmembership{Graduate Student Member,~IEEE}, Mingkun~Li$^{1}$,~\IEEEmembership{Graduate Student Member,~IEEE}, \\Tianqi~Mao$^{2}$,~\IEEEmembership{Member,~IEEE},
and Zhaocheng~Wang$^{1}$,~\IEEEmembership{Fellow,~IEEE}, 
 \\$^1$Department of Electronic Engineering, Tsinghua University, Beijing 100084, China 
 \\$^2$State Key Laboratory of Environment Characteristics and Effects for Near-space, \\Beijing Institute of Technology, Beijing 100081, China 
\vspace{-5mm}}
\maketitle

\begin{abstract}
Integrated sensing and communication (ISAC) waveform design adopting random communication signals has drawn growing attention due to its potential to exploit the entire energy of data-bearing signals for sensing, thereby improving resource efficiency and facilitating the reuse of existing communication infrastructure.
However, existing orthogonal waveforms, including single-carrier (SC) and orthogonal frequency-division multiplexing (OFDM),  rely on unitary modulation matrices, which limit the achievable sidelobe suppression within a prescribed two-dimensional (2D) delay-Doppler region of interest (RoI).
This raises a fundamental question: Can we overcome the limitation by relaxing the unitary constraint while preserving communication performance? 
To answer this question, we first derive a unified ambiguity function for both unitary and non-unitary modulation matrices. 
Furthermore, a non-orthogonal RoI-adaptive (NORA) waveform design is proposed to maximize the RoI-specific peak-to-sidelobe ratio (RoI-PSLR) by optimizing the modulation matrix subject to a constraint on the degree of non-unitarity.
To solve the non-convex problem, we develop a radially constrained Q-step (RCQ) algorithm combining singular-value projection and polar-decomposition-based optimization. 
Numerical results validate that our proposed NORA waveforms could achieve higher RoI-PSLR than existing waveforms while maintaining favorable communication performance.
\end{abstract}


\section{Introduction}
\label{S1}

Integrated sensing and communication (ISAC) is envisioned as a key enabling technology for sixth-generation (6G) wireless networks, allowing the two functionalities to share spectrum, hardware, and signal processing resources \cite{ref1, ref0,Kaushik_csm_24}.
By improving resource efficiency while enabling reliable connectivity and environmental sensing, ISAC holds great promise for emerging applications such as autonomous driving, extended reality, and the low-altitude economy \cite{ref2,Koivunen_spm_24}. 
To realize this potential, dual-functional waveform design plays a fundamental role, with existing approaches broadly categorized into sensing-centric and communication-centric paradigms \cite{ref3,zc}. 
Compared with sensing-centric approaches, communication-centric designs are particularly attractive for enabling sensing with existing communication waveforms, offering compatibility with established standards and infrastructure while minimizing modifications to communication systems \cite{ref4}.

A common strategy in communication-centric designs is to utilize deterministic components of communication waveforms for sensing, such as reference signals and pilot symbols \cite{ref5,ref6,ref7}. For instance, channel state information reference signals (CSI-RSs) are employed and jointly optimized for target sensing and channel estimation, improving both detection and estimation performance \cite{ref5}. In \cite{ref6}, sensing is performed using pilot symbols embedded in affine frequency-division multiplexing (AFDM) waveforms, with an optimized pilot structure that balances sensing performance and channel estimation accuracy. Beyond pilot-based approaches, \cite{ref7} allocates dedicated time-frequency resources within orthogonal frequency-division multiplexing (OFDM) frames for sensing and employs cross-domain waveform optimization to suppress sensing sidelobes. Despite their effectiveness, these methods leave a substantial portion of the transmitted energy carried by random communication data unexploited for sensing, potentially limiting the achievable sensing performance.

To fully exploit the sensing potential of communication waveforms, increasing attention has been devoted to utilizing random data symbols for sensing. Unlike deterministic sensing sequences, data-modulated waveforms exhibit stochastic ambiguity function characteristics, making their statistical analysis essential for sensing-oriented waveform design. 
In \cite{ref8}, the mean and variance of the squared ambiguity function magnitude of random OFDM signals were analytically characterized, revealing that constant-modulus modulation schemes, such as quadrature phase-shift keying (QPSK), minimize the variance of the ambiguity function. 
Furthermore, the optimality of OFDM waveforms for range sensing was demonstrated in \cite{ref9}, while the joint delay-Doppler performance was not explicitly considered.
More recently, \cite{ref4} systematically investigated the ambiguity function characteristics of representative orthogonal waveforms, including single-carrier (SC), OFDM, AFDM, and orthogonal time frequency space (OTFS). It was shown that unitary modulation imposes fundamental limitations on concentrating sidelobe suppression within a prescribed two-dimensional (2D) region of interest (RoI), thereby restricting the achievable peak-to-sidelobe ratio (PSLR) in that region. These findings motivate the exploration of waveform designs beyond the conventional orthogonal modulation framework.

Motivated by these limitations, this paper explores non-orthogonal modulation for communication-centric ISAC waveform design. By relaxing the unitary constraint on the modulation matrix, additional degrees of freedom are introduced to suppress sidelobes within RoI, while allowing a controllable tradeoff between sensing and communication performance. The main contributions are summarized as follows:
\begin{itemize}
    \item We derive a unified ambiguity function expression
    for both unitary and non-unitary modulation matrices.
    Based on this formulation, we propose non-orthogonal
    RoI-adaptive (NORA) waveform design to maximize the RoI-specific peak-to-sidelobe ratio (RoI-PSLR) under a prescribed non-unitarity constraint,
    thereby limiting communication performance degradation.

    \item We develop a radially constrained Q-step (RCQ)
    algorithm to solve the resulting non-convex problem,
    combining singular-value projection to enforce the
    non-unitarity constraint with polar-decomposition-based
    updates to enhance sidelobe suppression.

    \item Numerical results demonstrate that NORA achieves
    higher RoI-PSLR and lower missed detection probabilities
    than conventional orthogonal waveforms. Moreover, RCQ recovers known
    optimal waveform structures for one-dimensional RoIs,
    validating its generality.
\end{itemize}
\textit{Notations:}
$\mathbf{I}_N$ denotes the $N\times N$ identity matrix,
and $\mathbf{F}_N$ represents the normalized $N$-point
discrete Fourier transform (DFT) matrix.
For a matrix $\mathbf{X}$, $\mathrm{diag}(\mathbf{X})$
extracts its diagonal elements into a column vector,
whereas $\mathrm{Diag}(\mathbf{x})$ constructs a diagonal
matrix from the elements of a vector $\mathbf{x}$.
For a vector $\mathbf{x}$, $\sqrt{\mathbf{x}}$ denotes
the element-wise square root. $\mathrm{mod}\ N$ denotes the modulo-$N$ operation.


 
 
\section{System Model}
Consider a block of $N$ independent and identically distributed communication symbols
$\mathbf{s}=[s_0,s_1,\ldots,s_{N-1}]^T\in\mathbb{C}^N$, drawn from a constellation $\mathcal{S}$.
The symbols are modulated through a general modulation
matrix $\mathbf{U}\in\mathbb{C}^{N\times N}$. The resulting discrete-time transmitted signal is expressed as
\begin{equation}
    \mathbf{x}=\mathbf{U}\mathbf{s}
    =\sum_{n=0}^{N-1}s_n\mathbf{u}_n,
    \label{eq:transmit_signal}
\end{equation}
where $\mathbf{u}_n$ denotes the $n$-th column of $\mathbf{U}$. This general formulation encompasses conventional modulation schemes, such as SC signaling with $\mathbf{U}=\mathbf{I}_N$ and OFDM with $\mathbf{U}=\mathbf{F}_N^H$.
The communication symbols are assumed to be zero-mean, unit-power, and proper, satisfying \cite{ref8}
\begin{equation}
    \mathbb{E}[s_n]=0,\quad
    \mathbb{E}[|s_n|^2]=1,\quad
    \mathbb{E}[s_n^2]=0.
    \label{eq:symbol_statistics}
\end{equation}
These statistical properties hold for widely adopted
constellations, including QPSK and square quadrature amplitude modulation (QAM).


For the communication link, we consider an additive
white Gaussian noise (AWGN) channel, with the received
signal expressed as
\begin{equation}
    \mathbf{y}_{\mathrm{c}}
    =\mathbf{U}\mathbf{s}+\mathbf{w}_{\mathrm{c}},
    \label{eq:communication_model}
\end{equation}
where $\mathbf{w}_{\mathrm{c}}\sim
\mathcal{CN}(\mathbf{0},\sigma_{\mathrm{c}}^2\mathbf{I}_N)$
denotes the additive noise vector with variance
$\sigma_{\mathrm{c}}^2$.

For the sensing purpose, a monostatic sensing scenario is considered, where
the base station (BS) receives echoes reflected from $P$ point targets.
Each target is characterized by a complex reflection coefficient $\alpha_p$, an integer delay $l_p=\tau_p/T_s$, and an integer normalized Doppler shift $k_p=\nu_p NT_s$, where $\tau_p$ and $\nu_p$ denote the propagation delay and Doppler frequency shift of the $p$-th target, respectively, and $T_s$ is the sampling interval.
After sampling and assuming sufficient guard intervals to avoid inter-block interference, the received sensing signal is modeled as
\begin{equation}
    \mathbf{y}_{\mathrm{s}}
    =\sum_{p=1}^{P}
    \alpha_p\mathbf{D}_{k_p}
    \mathbf{\Pi}_{l_p}\mathbf{x}
    +\mathbf{w}_{\mathrm{s}},
    \label{eq:sensing_model}
\end{equation}
where
$\mathbf{w}_{\mathrm{s}}\sim
\mathcal{CN}(\mathbf{0},\sigma_{\mathrm{s}}^2\mathbf{I}_N)$
is the sensing noise. The matrices $\mathbf{\Pi}_{l}$ and $\mathbf{D}_{k}$ represent the discrete delay and Doppler operators, respectively, defined as
\begin{equation}
    [\mathbf{\Pi}_{l}\mathbf{x}]_n
    =x_{(n-l)\bmod N},
    \label{eq:delay_operator}
\end{equation}
\begin{equation}
    \mathbf{D}_{k}
    =\mathrm{Diag}
    \left(
    1,e^{j2\pi k/N},\ldots,
    e^{j2\pi k(N-1)/N}
    \right).
    \label{eq:doppler_operator}
\end{equation}

Since the transmitted signal $\mathbf{x}$ is known at the BS, the target delay and Doppler parameters can be estimated via matched filtering. Specifically, the delay-Doppler response is given by
\begin{equation}
    Z(l,k)
    =\mathbf{x}^H
    \mathbf{\Pi}_l^H
    \mathbf{D}_k^H
    \mathbf{y}_{\mathrm{s}},
    \label{eq:matched_filter}
\end{equation}
where $(l,k)$ denotes a candidate delay-Doppler pair,
with $l,k\in\{-\lfloor N/2\rfloor,\ldots,
\lceil N/2\rceil-1\}$.
In practical sensing applications, particularly short-range radar, the target delay and Doppler
shifts are typically confined to a limited region of interest (RoI), defined as
\begin{equation}
    \mathcal{R}
    =\left\{(l,k)\mid
    -L\leq l\leq L,\;
    -K\leq k\leq K
    \right\},
    \label{eq:roi_definition}
\end{equation}
where $L$ and $K$ denote the maximum delay and Doppler indices of interest, respectively.
The target parameters can then be identified from
the peaks of the matched-filter response
$|Z(l,k)|^2$ over the delay-Doppler search region.
In particular, the response of a single target
is governed by the correlation between the
transmitted signal and its delayed and
Doppler-shifted replicas. This motivates the
ambiguity function analysis in the following
section.

\section{Ambiguity Function Analysis}
\label{sec:af_analysis}

In this section, we derive a unified expression for the
expected squared magnitude of the ambiguity function
under a general modulation matrix, encompassing both
unitary and non-unitary modulation schemes.
For the transmitted signal $\mathbf{x}=\mathbf{U}\mathbf{s}$,
the discrete delay-Doppler ambiguity function is defined as \cite{ref4}
\begin{equation}
    \mathcal{A}_{\mathbf{x}}(l,k)
    =\mathbf{x}^H\mathbf{\Pi}_l^H
    \mathbf{D}_k^H\mathbf{x},
    \label{eq:af_definition}
\end{equation}
where $l$ and $k$ denote the integer delay and
Doppler indices, respectively.
Substituting $\mathbf{x}=\mathbf{U}\mathbf{s}$
into \eqref{eq:af_definition} yields
\begin{equation}
    \mathcal{A}_{\mathbf{x}}(l,k)
    =\mathbf{s}^H\mathbf{U}^H
    \mathbf{\Pi}_l^H\mathbf{D}_k^H
    \mathbf{U}\mathbf{s}
    =\mathbf{s}^H\mathbf{B}_{l,k}\mathbf{s},
    \label{eq:af_quadratic}
\end{equation}
where
$\mathbf{B}_{l,k}
=\mathbf{U}^H\mathbf{\Pi}_l^H
\mathbf{D}_k^H\mathbf{U}$.

Since the transmitted waveform depends on the random
communication symbols, its ambiguity function is
also data-dependent. To characterize the sensing
performance independently of individual symbol
realizations, we consider the expected squared
magnitude of the ambiguity function.

Based on \eqref{eq:af_quadratic}, the squared
magnitude of the ambiguity function is expressed as
\begin{equation}
\begin{aligned}
    |\mathcal{A}_{\mathbf{x}}(l,k)|^2
    &=\left|
    \mathbf{s}^H\mathbf{B}_{l,k}\mathbf{s}
    \right|^2 \\
    &=\sum_{i,j,m,n=0}^{N-1}
    [\mathbf{B}_{l,k}]_{i,j}
    [\mathbf{B}_{l,k}]_{m,n}^{*}
    s_i^{*}s_j s_m s_n^{*}.
\end{aligned}
\label{eq:af_squared}
\end{equation}
To evaluate its expectation, we denote the fourth-order moment of the communication symbols as
$\mu_4=\mathbb{E}[|s_n|^4]$.
Under the symbol statistics in
\eqref{eq:symbol_statistics}, the fourth-order
moment satisfies
\begin{equation}
\begin{aligned}
    \mathbb{E}[s_i^{*}s_j s_m s_n^{*}]
    \!=\!\delta_{ij}\delta_{mn}
    \!+\!\delta_{im}\delta_{jn} \!+\!(\mu_4\!-\!2)
    \delta_{ij}\delta_{jm}\delta_{mn},
\end{aligned}
\label{eq:fourth_order_moment}
\end{equation}
where $\delta_{ij}$ denotes the Kronecker delta.
Substituting \eqref{eq:fourth_order_moment}
into \eqref{eq:af_squared} yields
\begin{equation}
\begin{aligned}
    &\mathbb{E}_{\mathbf{s}}
    [|\mathcal{A}_{\mathbf{x}}(l,k)|^2] \\
    &=
    |\mathrm{Tr}(\mathbf{B}_{l,k})|^2
    +\|\mathbf{B}_{l,k}\|_F^2 
    +(\mu_4-2)
    \|\mathrm{diag}(\mathbf{B}_{l,k})\|_2^2,
    \label{eq:expected_af_matrix}
\end{aligned}
\end{equation}
where $\|\cdot\|_F$ denotes the Frobenius norm.


\section{NORA Waveform Design and Proposed RCQ Algorithm}
\label{sec:problem_algorithm}

Building upon the expected squared ambiguity function
derived in Section~\ref{sec:af_analysis}, we first formulate
the non-orthogonal RoI-adaptive (NORA) waveform design
as a modulation matrix optimization problem that maximizes
the RoI-PSLR under a prescribed non-unitarity constraint.
We then develop a radially constrained Q-step (RCQ)
algorithm to solve the resulting non-convex problem.

\subsection{NORA Waveform Design Formulation}

To characterize the sensing performance within a
prescribed RoI, we define the expected ambiguity
energy as
\begin{equation}
    \mathcal{E}_{l,k}(\mathbf{U})
    =
    \mathbb{E}_{\mathbf{s}}
    \left[
    \left|
    \mathcal{A}_{\mathbf{x}}(l,k)
    \right|^2
    \right],
    \label{eq:expected_af_energy}
\end{equation}
which is explicitly given by
\eqref{eq:expected_af_matrix}.
Excluding the mainlobe, the sidelobe index set
within the RoI is defined as
\begin{equation}
    \mathcal{R}_{\mathrm{sl}}
    =
    \mathcal{R}\setminus\{(0,0)\}.
    \label{eq:roi_sidelobe_set}
\end{equation}
Accordingly, the RoI-PSLR is expressed as
\begin{equation}
    \mathrm{PSLR}_{\mathcal{R}}(\mathbf{U})
    =
    \frac{
    \mathcal{E}_{0,0}(\mathbf{U})
    }{
    \displaystyle
    \max_{(l,k)\in\mathcal{R}_{\mathrm{sl}}}
    \mathcal{E}_{l,k}(\mathbf{U})
    }.
    \label{eq:roi_pslr}
\end{equation}

From the communication perspective, unitary
modulation preserves the Euclidean distances
between symbol vectors, thereby avoiding
distance distortion induced by modulation.
However, strict unitarity limits the flexibility
of ambiguity function shaping.
To balance these competing requirements,
we introduce controlled non-unitarity,
quantified by
\begin{equation}
    d(\mathbf{U})
    =
    \frac{
    \left\|
    \mathbf{U}^{H}\mathbf{U}
    -
    \mathbf{I}_{N}
    \right\|_{F}
    }{\sqrt{N}}.
    \label{eq:nonunitarity_measure}
\end{equation}
Here, $d(\mathbf{U})=0$ corresponds to unitary
modulation, while larger values indicate
greater deviations from unitarity.

The proposed NORA waveform design is 
formulated as
\begin{subequations}
\label{eq:original_optimization}
\begin{align}
    \underset{\mathbf{U}\in\mathbb{C}^{N\times N}}
    {\operatorname{maximize}}
    \quad&
    \mathrm{PSLR}_{\mathcal{R}}(\mathbf{U})
    \label{eq:original_optimization_objective}\\
    \operatorname{subject\;to}
    \quad&
    \operatorname{Tr}
    \left(
    \mathbf{U}^{H}\mathbf{U}
    \right)
    =N,
    \label{eq:optimization_power_constraint}\\
    &
    d(\mathbf{U})\leq\delta,
    \label{eq:optimization_nonunitarity_constraint}
\end{align}
\end{subequations}
where the first constraint ensures a fixed
average transmit power, while the second
limits the deviation from unitary modulation within the threshold $\delta$
to control communication performance degradation.

The optimization problem in
\eqref{eq:original_optimization} is non-convex,
and its objective is nonsmooth due to the
maximum sidelobe term.
To facilitate gradient-based optimization,
we first exploit the monotonicity of the
logarithm to obtain the equivalent objective, which can be written as
\begin{equation}
    f(\mathbf{U})
    =
    \log\mathcal{E}_{0,0}(\mathbf{U})
    -
    \log\left(
    \max_{(l,k)\in\mathcal{R}_{\mathrm{sl}}}
    \mathcal{E}_{l,k}(\mathbf{U})
    \right).
    \label{eq:log_pslr_objective}
\end{equation}
We then approximate the maximum sidelobe
term using the log-sum-exp function,
\begin{equation}
    \phi_{\tau}(\mathbf{U})
    =
    \frac{1}{\tau}
    \log
    \sum_{(l,k)\in\mathcal{R}_{\mathrm{sl}}}
    \exp\left(
    \tau\log\mathcal{E}_{l,k}(\mathbf{U})
    \right),
    \label{eq:smooth_maximum}
\end{equation}
where $\tau>0$ controls the approximation
accuracy. The resulting smooth objective is
\begin{equation}
    f_{\tau}(\mathbf{U})
    =
    \log\mathcal{E}_{0,0}(\mathbf{U})
    -
    \phi_{\tau}(\mathbf{U}).
    \label{eq:smooth_objective}
\end{equation}
Let $N_{\mathcal{R}}=|\mathcal{R}_{\mathrm{sl}}|$.
The approximation error is bounded by
\begin{equation}
\begin{aligned}
    \max_{(l,k)\in\mathcal{R}_{\mathrm{sl}}}
    \log\mathcal{E}_{l,k}(\mathbf{U})
    \leq&
    \;\phi_{\tau}(\mathbf{U})\\
    \leq&
    \max_{(l,k)\in\mathcal{R}_{\mathrm{sl}}}
    \log\mathcal{E}_{l,k}(\mathbf{U})
    +
    \frac{\log N_{\mathcal{R}}}{\tau}.
\end{aligned}
\label{eq:smooth_maximum_bound}
\end{equation}
Hence, the approximation becomes tighter
as $\tau$ increases.

The original problem is consequently
approximated by the following smooth
optimization problem:
\begin{subequations}
\label{eq:smooth_optimization}
\begin{align}
    \underset{\mathbf{U}\in\mathbb{C}^{N\times N}}
    {\operatorname{maximize}}
    \quad&
    f_{\tau}(\mathbf{U})
    \label{eq:smooth_optimization_objective}\\
    \operatorname{subject\;to}
    \quad&
    (\ref{eq:optimization_power_constraint}),~
    (\ref{eq:optimization_nonunitarity_constraint}).
\end{align}
\end{subequations}


\subsection{Proposed RCQ Algorithm}
\label{subsec:rcq_algorithm}

Although the objective of
\eqref{eq:smooth_optimization} is continuously
differentiable, the resulting problem remains non-convex
due to the nonlinear dependence of
$\mathcal{E}_{l,k}(\mathbf{U})$ on the modulation matrix
and the non-convex feasible set characterized by
$\mathbf{U}^{H}\mathbf{U}$. We therefore propose a
\emph{radially constrained Q-step} (RCQ) algorithm to
obtain a feasible solution.

At each iteration, the RCQ algorithm consists of three
main operations. First, the modulation matrix is updated
along the ascent direction of the smooth objective
$f_{\tau}(\mathbf{U})$. Second, the tentative matrix is
radially projected onto the feasible set defined by the
transmit power and non-unitarity constraints. Third, a
Q-step refines the unitary factor of the modulation matrix
while preserving its singular values and, consequently,
its non-unitarity level.
The individual operations are detailed in the following.

\subsubsection{Step 1: Gradient-Ascent Update}
\label{subsubsec:gradient_ascent}
The first step of the RCQ algorithm updates the
modulation matrix along the ascent direction of the
smooth objective $f_{\tau}(\mathbf{U})$. 

According to the
Wirtinger-gradient convention, the gradient of
(\ref{eq:expected_af_energy}) is given by
\begin{equation}
\begin{aligned}
    \frac{\partial \mathcal{E}_{l,k}(\mathbf{U})}{\partial  \mathbf{U}}
    &={}
    \mathbf{M}_{l,k}\mathbf{U}
    \Big[
    b_{l,k}^{*}\mathbf{I}_{N}
    +
    \mathbf{B}_{l,k}^{H}
    +
    (\mu_4-2)\mathbf{C}_{l,k}^{H}
    \Big]
    \\
    &+
    \mathbf{M}_{l,k}^{H}\mathbf{U}
    \Big[
    b_{l,k}\mathbf{I}_{N}
    +
    \mathbf{B}_{l,k}
    +
    (\mu_4-2)\mathbf{C}_{l,k}
    \Big],
\end{aligned}
\label{eq:expected_energy_gradient}
\end{equation}
where $\mathbf{M}_{l,k} = \mathbf{\Pi}_l^H
\mathbf{D}_k^H$, $b_{l,k}=\operatorname{Tr}\left(\mathbf{B}_{l,k}\right)$, and $\mathbf{C}_{l,k}=\operatorname{Diag}
    \left(
    \operatorname{diag}
    \left(
    \mathbf{B}_{l,k}
    \right)
    \right)$ .
The partial derivative of the log-sum-exp function
$\phi_{\tau}(\mathbf{U})$ with respect to
$\log
    \mathcal{E}_{l,k}(\mathbf{U})$ is
\begin{equation}
\begin{aligned}
    \frac{
    \partial\phi_{\tau}(\mathbf{U})
    }{
    \partial \log
    \mathcal{E}_{l,k}(\mathbf{U})
    }
    &=
   \frac{
    \mathcal{E}_{l,k}^{\tau}(\mathbf{U})
    }{
    \displaystyle
    \sum_{(l',k')\in\mathcal{R}_{\mathrm{sl}}}
    \mathcal{E}_{l',k'}^{\tau}(\mathbf{U})
    }\triangleq
    \omega_{l,k}^{(\tau)}(\mathbf{U}).
\end{aligned}
\label{eq:lse_weight_derivation}
\end{equation}
Since
\begin{equation}
     \frac{ \partial \log\mathcal{E}_{l,k}(\mathbf{U})}{
    \partial  \mathbf{U} }
    =
    \frac{1}{
    \mathcal{E}_{l,k}(\mathbf{U})
    } \frac{\partial \mathcal{E}_{l,k}(\mathbf{U})}{\partial  \mathbf{U}},
    \label{eq:log_energy_gradient}
\end{equation}
the chain rule gives
\begin{equation}
\begin{aligned}
    \frac{
    \partial\phi_{\tau}(\mathbf{U})
    }{
    \partial \mathbf{U}
    }
    =
    \sum_{(l,k)\in\mathcal{R}_{\mathrm{sl}}}
      \frac{\omega_{l,k}^{(\tau)}(\mathbf{U})}{
    \mathcal{E}_{l,k}(\mathbf{U})
    } \frac{\partial \mathcal{E}_{l,k}(\mathbf{U})}{\partial  \mathbf{U}}.
\end{aligned}
\label{eq:smooth_sidelobe_gradient}
\end{equation}
Combining \eqref{eq:smooth_objective} and
\eqref{eq:smooth_sidelobe_gradient}, the gradient of the objective is
\begin{equation}
\begin{aligned}
    \frac{
    \partial f_{\tau}(\mathbf{U})
    }{
    \partial \mathbf{U}
    }
    \!= \!
    \frac{1}{\mathcal{E}_{0,0}(\mathbf{U})}
    \frac{\partial \mathcal{E}_{0,0}(\mathbf{U})}{\partial  \mathbf{U}}\! -\!\!\!\!\!\!\!\!\sum_{(l,k)\in\mathcal{R}_{\mathrm{sl}}}
      \frac{\omega_{l,k}^{(\tau)}(\mathbf{U})}{
    \mathcal{E}_{l,k}(\mathbf{U})
    } \frac{\partial \mathcal{E}_{l,k}(\mathbf{U})}{\partial  \mathbf{U}}.
\end{aligned}
\label{eq:smooth_objective_gradient}
\end{equation}

After obtaining the gradient in closed form, we now use
it to construct the ascent direction of the RCQ update.
Specifically, at the $t$-th iteration, the gradient is evaluated
at the current feasible iterate $\mathbf{U}^{(t)}$ as
\begin{equation}
    \mathbf{G}^{(t)}
    =
    \left.
    \frac{
    \partial f_{\tau}(\mathbf{U})
    }{
    \partial \mathbf{U}
    }\right|_{\mathbf{U}=\mathbf{U}^{(t)}}.
    \label{eq:gradient_at_current_iterate}
\end{equation}
To reduce the sensitivity of the update to the gradient
magnitude, we use the normalized ascent direction.
The modulation matrix is then updated as
\begin{equation}
    \widetilde{\mathbf{U}}^{(t+1)}
    =
    \mathbf{U}^{(t)}
    +
    \eta_t
    \frac{
     \mathbf{G}^{(t)}
     }{
     \left\|
     \mathbf{G}^{(t)}
     \right\|_F
    },
    \label{eq:gradient_ascent_step}
\end{equation}
where $\eta_t>0$ is the step size.

\subsubsection{Step 2: Radial Projection}
\label{subsubsec:radial_projection}

The tentative matrix
$\widetilde{\mathbf{U}}^{(t+1)}$ obtained from \eqref{eq:gradient_ascent_step} is not necessarily feasible. We therefore apply a radial projection in the squared-singular-value domain to enforce the transmit power and non-unitarity constraints.

Consider the singular value decomposition of $\widetilde{\mathbf{U}}^{(t+1)}$, which can be written as
\begin{equation}
    \widetilde{\mathbf{U}}^{(t+1)}
    =
    \mathbf{P}^{(t+1)}
    \operatorname{Diag}
    \left(
    \widetilde{\boldsymbol{\sigma}}^{(t+1)}
    \right)
    \left(
    \mathbf{V}^{(t+1)}
    \right)^H.
    \label{eq:trial_svd}
\end{equation}
The normalized squared singular values are defined as
\begin{equation}
    \widetilde{\lambda}_{n}^{(t+1)}
    \!=\!\!
    \
    N\left(\widetilde{\sigma}_{n}^{(t+1)}\right)^2 \!/\!
    \displaystyle
    \sum_{m=1}^{N}
    \left(\widetilde{\sigma}_{m}^{(t+1)}\right)^2
    ,
    ~ n\!=\!0,\ldots,N\!-\!1.
    \label{eq:normalized_squared_singular_values}
\end{equation}
The normalization in
\eqref{eq:normalized_squared_singular_values} guarantees
$\mathbf{1}_N^T \widetilde{\boldsymbol{\lambda}}^{(t+1)}=N$,
which is equivalent to the transmit power constraint.
It remains to enforce the non-unitarity constraint.

For a power-normalized modulation matrix, let
$\boldsymbol{\lambda}$ denote its squared singular
values. Using
$\mathbf{U}^H\mathbf{U}
=
\mathbf{V}\operatorname{Diag}
(\boldsymbol{\lambda})\mathbf{V}^H$
and the unitary invariance of the Frobenius norm, we have
\begin{equation}
\begin{aligned}
    \left\|
    \mathbf{U}^H\mathbf{U}
    -
    \mathbf{I}_N
    \right\|_F
 =
    \left\|
    \boldsymbol{\lambda}
    -
    \mathbf{1}_N
    \right\|_2.
\end{aligned}
\label{eq:gram_distance_singular_values}
\end{equation}
Therefore,
\eqref{eq:optimization_nonunitarity_constraint} is
equivalent to
\begin{equation}
    \left\|
    \boldsymbol{\lambda}
    -
    \mathbf{1}_N
    \right\|_2
    \leq
    \sqrt{N}\delta.
    \label{eq:nonunitarity_ball}
\end{equation}
Thus, the feasible squared singular values lie inside a
Euclidean ball centered at the unitary point
$\mathbf{1}_N$.
If $\widetilde{\boldsymbol{\lambda}}^{(t+1)}$
lies outside this ball, it is projected onto the boundary
along the radial direction
$\widetilde{\boldsymbol{\lambda}}^{(t+1)}
-\mathbf{1}_N$. Specifically,
\begin{equation}
    \overline{\boldsymbol{\lambda}}^{(t+1)}
    =
    \mathbf{1}_N
    +
    \rho_t
    \left(
    \widetilde{\boldsymbol{\lambda}}^{(t+1)}
    -
    \mathbf{1}_N
    \right),
    \label{eq:radial_eigenvalue_projection}
\end{equation}
where
\begin{equation}
    \rho_t
    =
    \min\left\{
    1,\,
    \frac{
    \sqrt{N}\delta
    }{
    \left\|
    \widetilde{\boldsymbol{\lambda}}^{(t+1)}
    -
    \mathbf{1}_N
    \right\|_2
    }
    \right\}.
    \label{eq:radial_scaling_factor}
\end{equation}
When the tentative point is feasible, $\rho_t=1$ and it
remains unchanged. Otherwise, $\rho_t<1$ contracts its
distance from $\mathbf{1}_N$ to exactly
$\sqrt{N}\delta$. Since the projection is a convex
combination of
$\mathbf{1}_N$ and
$\widetilde{\boldsymbol{\lambda}}^{(t+1)}$, it preserves
both the nonnegativity of the squared singular values and
their sum.
The projected matrix is reconstructed as
\begin{equation}
    \overline{\mathbf{U}}^{(t+1)}
    =
    \mathbf{P}^{(t+1)}
    \operatorname{Diag}
    \left(
    \sqrt{
    \overline{\boldsymbol{\lambda}}^{(t+1)}
    }
    \right)
    \left(
    \mathbf{V}^{(t+1)}
    \right)^H.
    \label{eq:radial_matrix_projection}
\end{equation}

\subsubsection{Step 3: Q-Step Refinement}
\label{subsubsec:q_step}

The radial projection restores feasibility by modifying
the singular values. We next refine the unitary factor of
the projected matrix without changing these singular
values.

Consider the polar decomposition
\begin{equation}
    \overline{\mathbf{U}}^{(t+1)}
    =
    \mathbf{Q}^{(t+1)}
    \mathbf{H}^{(t+1)},
    \label{eq:polar_decomposition}
\end{equation}
where $\mathbf{Q}^{(t+1)}$ is unitary and
$\mathbf{H}^{(t+1)}\succeq\mathbf{0}$.
With $\mathbf{H}^{(t+1)}$ treated as constant, the
Q-step optimizes the composite objective
$f_{\tau}(\mathbf{Q}\mathbf{H}^{(t+1)})$ over the
unitary factor $\mathbf{Q}$. The ascent direction
with respect to  $\mathbf{Q}$ can be expressed as
\begin{equation}
    \mathbf{G}_{Q}^{(t+1)}
    =
    \left.
    \frac{
    \partial f_{\tau}(\mathbf{U})
    }{
    \partial\mathbf{U}
    }
    \right|_{
    \mathbf{U}
    =
    \overline{\mathbf{U}}^{(t+1)}
    }
    \mathbf{H}^{(t+1)}.
    \label{eq:q_factor_derivative}
\end{equation}
The unitary factor is then updated as 
\begin{equation}
\begin{aligned}
    \widetilde{\mathbf{Q}}^{(t+1)}
    &=
    \mathbf{Q}^{(t+1)}
    +
    \eta_{Q,t}
    \mathbf{G}_{Q}^{(t+1)}, 
\end{aligned}
\label{eq:q_factor_update}
\end{equation}
where $\eta_{Q,t}>0$ is the Q-step size. 
Since $\widetilde{\mathbf{Q}}^{(t+1)}$ is not
necessarily unitary, it is mapped back to the unitary
group using the standard polar retraction
\cite{ref10}:
\begin{equation}
    \mathbf{Q}_{+}^{(t+1)}
    =
    \operatorname{polar}
    \left(
    \widetilde{\mathbf{Q}}^{(t+1)}
    \right).
    \label{eq:q_polar_retraction}
\end{equation}
The next RCQ
iterate is then given by
\begin{equation}
    \mathbf{U}^{(t+1)}
    =
    \mathbf{Q}_{+}^{(t+1)}
    \mathbf{H}^{(t+1)}.
    \label{eq:q_matrix_update}
\end{equation}
The Q-step can further improve the ambiguity
structure while preserving both the transmit power and
the non-unitarity level.

\begin{algorithm}[t]
\caption{RCQ Algorithm for RoI-PSLR Maximization}
\label{alg:rcq}
\begin{algorithmic}[1]
\REQUIRE RoI $\mathcal{R}$, non-unitarity budget
$\delta$, continuation schedule
$\{\tau_r,T_r\}_{r=1}^{R}$, and number of restarts $M$
\ENSURE Optimized modulation matrix $\mathbf{U}^{\star}$

\STATE
$\mathrm{PSLR}_{\mathrm{best}}\leftarrow-\infty$

\FOR{$m=1,\ldots,M$}
    \STATE Generate a random unitary initialization
    $\mathbf{U}\leftarrow\mathbf{U}^{(0)}_m$

    \FOR{$r=1,\ldots,R$}
        \STATE Set $\tau\leftarrow\tau_r$

        \FOR{$t=1,\ldots,T_r$}
            \STATE Compute
            $\mathbf{G}
            \leftarrow
            \partial f_{\tau}(\mathbf{U})/
            \partial\mathbf{U}$

            \STATE
            $\widetilde{\mathbf{U}}
            \leftarrow
            \mathbf{U}
            +
            \eta_t\mathbf{G}/\|\mathbf{G}\|_F$

            \STATE Radially project
            $\widetilde{\mathbf{U}}$
            to obtain $\overline{\mathbf{U}}$
            using \eqref{eq:radial_matrix_projection}

            \STATE Apply the Q-step to
            $\overline{\mathbf{U}}$
            and update $\mathbf{U}$
            using \eqref{eq:q_matrix_update}
        \ENDFOR
    \ENDFOR

    \STATE
    $\gamma_m
    \leftarrow
    \mathrm{PSLR}_{\mathcal{R}}(\mathbf{U}_{m}^{\mathrm{final}})$

    \IF{$\gamma_m>\mathrm{PSLR}_{\mathrm{best}}$}
        \STATE
        $(\mathbf{U}^{\star},
        \mathrm{PSLR}_{\mathrm{best}})
        \leftarrow
        (\mathbf{U}_{m}^{\mathrm{final}},\gamma_m)$
    \ENDIF
\ENDFOR

\RETURN $\mathbf{U}^{\star}$
\end{algorithmic}
\end{algorithm}

The preceding three operations define a single RCQ
iteration for a fixed sharpness parameter $\tau$. To
gradually approach the original maximum-sidelobe
objective, we organize the iterations into $R$
continuation stages. At stage $r$, the sharpness
parameter is set to $\tau_r$ for $T_r$ iterations, where
\begin{equation}
    0<\tau_1<\tau_2<\cdots<\tau_R.
    \label{eq:sharpness_schedule}
\end{equation}
The output of stage $r$ is used to initialize stage
$r+1$. The smaller values of $\tau_r$ in the early stages
provide a smoother optimization landscape, whereas the
larger values in the later stages yield a closer
approximation to the maximum sidelobe.

Since problem \eqref{eq:smooth_optimization} is
non-convex, the final solution may depend on the
initialization. To improve robustness, we run the RCQ
procedure from $M$ independent random unitary
initializations. All runs use the same non-unitarity
budget and sharpness schedule. Among the resulting
candidates, the matrix attaining the largest exact
RoI-PSLR is selected as
\begin{equation}
    \mathbf{U}^{\star}
    =
    \underset{m=1,\ldots,M}
    {\operatorname{arg\,max}}
    \;
    \mathrm{PSLR}_{\mathcal R}
    \left(
    \mathbf{U}_{m}^{\mathrm{final}}
    \right),
    \label{eq:best_restart_selection}
\end{equation}
where $\mathbf{U}_{m}^{\mathrm{final}}$ denote the final iteration result of the $m$-th trial.
The complete RCQ procedure is summarized in
Algorithm~\ref{alg:rcq}.

\section{Numerical Results}
\label{S5}

\begin{figure}[!t]
\vspace{-1mm}
\center
\includegraphics[width=.9\linewidth, keepaspectratio]{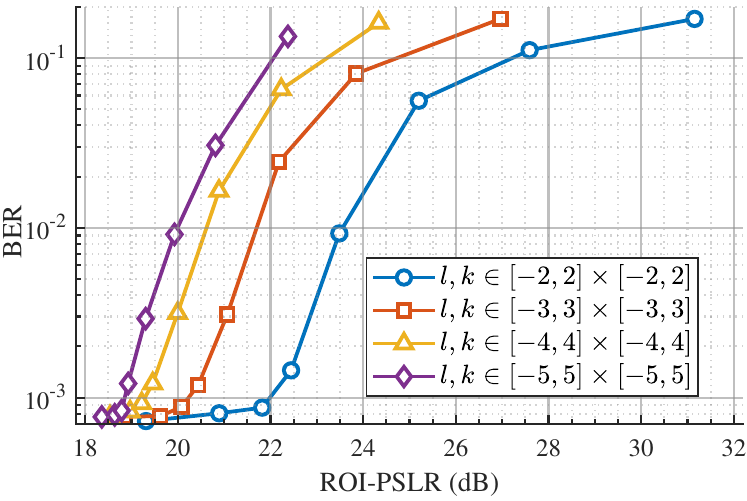}	
 \vspace*{-2mm}
\caption{BER versus RoI-PSLR under different RoI configurations.}
\label{fig1}
\vspace{-3mm}
\end{figure}

In this section, simulations are conducted to evaluate the proposed NORA waveform and the RCQ algorithm in terms of sensing performance, communication reliability, and design generality. Unless otherwise specified, the waveform dimension is set to $N=64$, and the entries of the data vector are independently drawn from the QPSK constellation with unit average symbol energy.
In the RCQ algorithm, the step size $\eta_t$ follows a cosine-decay rule, with
its base coefficient set to $\eta_0=0.08$.
For each $\delta$, RCQ
is independently initialized from $M=6$ random unitary matrices
$\{\mathbf{U}_m^{(0)}\}_{m=1}^{M}$, and the one attaining the
largest exact $\mathrm{PSLR}_{\mathcal{R}}$ is retained as
$\mathbf{U}^{\star}$. 
For communication evaluation, QPSK transmission over an AWGN channel is considered, and a linear minimum mean-square error (MMSE) equalizer is employed at the receiver.

Figure~\ref{fig1} illustrates the tradeoff
between the bit error rate (BER), evaluated at a communication
SNR ($\text{SNR}_{\mathrm{c}}$) of $10$ dB, and RoI-PSLR under different RoI
configurations. Each curve is obtained by varying
the non-unitarity budget $\delta$ and optimizing
the modulation matrix using the proposed RCQ algorithm.
As $\delta$ increases, the additional design
freedom enables more effective sidelobe suppression,
at the expense of increased BER. Notably, the
achievable tradeoff strongly depends on the RoI
configuration. For instance, at a BER of approximately
$10^{-2}$, the achievable PSLR exceeds $23.5$ dB
for the smallest RoI, compared with approximately
$20$ dB for the largest RoI. This is because a smaller RoI involves fewer sidelobes to suppress, allowing the desired PSLR to be achieved with less deviation from unitary modulation and hence a smaller communication performance penalty. Consequently, NORA can achieve a more favorable sensing-communication tradeoff by tailoring sidelobe suppression to specific sensing requirements.

 \begin{figure}[t]
    \centering
    \subfloat[]{
        \includegraphics[width=0.8\linewidth]{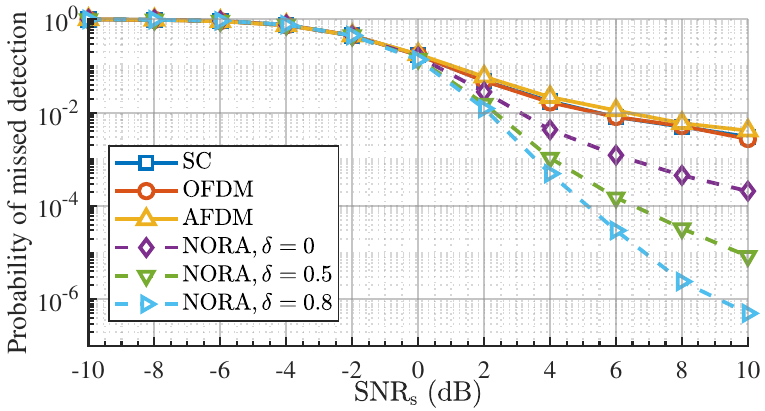}
        \label{fig:subfig_a}
    }
    \hfill
    \subfloat[]{
        \includegraphics[width=0.8\linewidth]{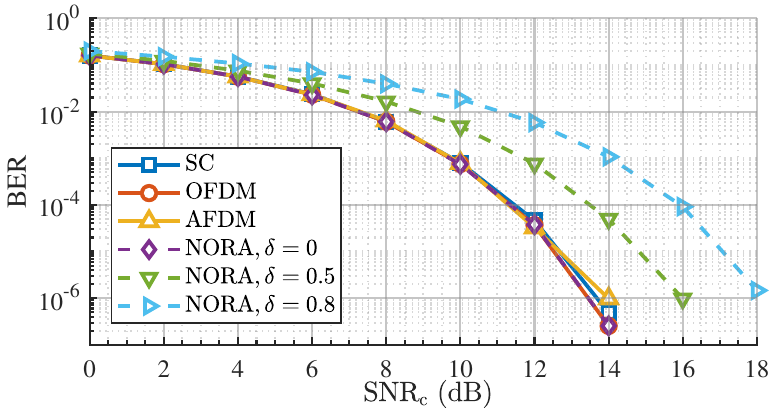}
        \label{fig:subfig_b}
    }
    \caption{Comparison of NORA and conventional waveforms: (a) probability of missed detection with respect to $\mathrm{SNR}_\mathrm{s}$; (b) BER with respect to $\mathrm{SNR}_\mathrm{c}$.}
    \label{fig2}
\end{figure}

Figure~\ref{fig2} compares the proposed
NORA waveforms optimized under $\delta=0$, $0.5$,
and $0.8$ with conventional SC, OFDM,
and AFDM waveforms. The sensing performance is evaluated in terms of the probability of missed detection with a false-alarm probability of $10^{-3}$, while communication reliability is measured by BER.
As shown in Fig.~\ref{fig2}(a),
NORA achieves substantially lower missed detection
probabilities as the non-unitarity budget increases.
In particular, the waveform optimized with
$\delta=0.8$ consistently outperforms the
conventional unitary waveforms at high sensing SNR ($\text{SNR}_{\mathrm{s}}$). This confirms that the
additional degrees of freedom introduced by
controlled non-unitarity can translate into
tangible improvements in target detection.
Meanwhile, Fig.~\ref{fig2}(b)
illustrates the corresponding communication
performance. Although increasing $\delta$
introduces a BER penalty, the degradation
remains controllable through the non-unitarity
constraint. These results demonstrate that
NORA can achieve substantial sensing gains
while explicitly balancing the associated
communication performance loss.

\begin{figure}[!t]
\vspace{-1mm}
\center
\includegraphics[width=.9\linewidth, keepaspectratio]{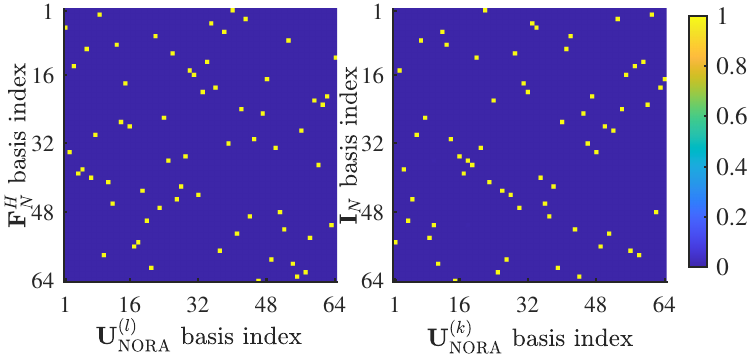}	
 \vspace*{-2mm}
\caption{Magnitude structures of $\mathbf{F}_N\mathbf{U}_{\mathrm{NORA}}^{(l)}$ (left)
and $\mathbf{I}_N^H\mathbf{U}_{\mathrm{NORA}}^{(k)}$ (right).}
\label{fig3}
\vspace{-3mm}
\end{figure}

To further examine the generality of the proposed framework,
we consider two special RoI configurations restricted to
the delay and Doppler axes, respectively.
Specifically, with $\delta=0$, we optimize the modulation
matrices for the delay-only RoI ($k=0$) and Doppler-only
RoI ($l=0$), yielding $\mathbf{U}_{\mathrm{NORA}}^{(l)}$
and $\mathbf{U}_{\mathrm{NORA}}^{(k)}$, respectively.
We then multiply the optimized matrices by the Hermitian
transposes of the corresponding known optimal modulation
matrices, namely OFDM and SC.
As shown in Fig.~\ref{fig3}, the resulting matrices
exhibit permutation matrix structures in magnitude,
indicating that the optimized waveforms differ from
the known optimal ones only in basis ordering and phase.
Since these differences do not affect the considered performance, the results confirm that the
proposed RCQ algorithm can recover known optimal
waveform structures, demonstrating its generality
across different RoI.

\section{Conclusion}
 
\label{S6}
In this paper, we investigated non-unitary waveform design for communication-centric ISAC to overcome the sensing limitations of conventional unitary modulation. Based on a unified ambiguity function analysis, we developed the NORA framework to improve sensing performance through controlled non-unitarity, together with the RCQ algorithm for efficient waveform optimization. Numerical results demonstrated that, at a sensing SNR of $10$ dB, NORA with $\delta=0.8$ reduces the missed detection probability by approximately three orders of magnitude compared with conventional unitary waveforms. Furthermore, the proposed framework recovers known optimal waveform structures for one-dimensional RoIs, demonstrating its generality across different sensing requirements.

\small{\section*{Acknowledgment}
This work was supported in part by the National Natural Science Foundation of China under Grant 62471275 and in part by the State Key Laboratory of Environment Characteristics and Effects for Near-space under Grant 2025NS10. \emph{(Corresponding author: Zhaocheng Wang.)}}

\end{document}